\documentclass[twocolumn,superscriptaddress,aps,prb,longbibliography]{revtex4-2}
\usepackage[utf8]{inputenc}
\usepackage[T1]{fontenc}
\usepackage{newtxtext,newtxmath}
\usepackage{graphicx}
\usepackage[colorlinks]{hyperref}
\usepackage{bm}
\usepackage{microtype}
\usepackage{physics}
\usepackage{xcolor}
\usepackage[caption=false]{subfig}
\usepackage{mwe}
\usepackage{relsize}
\usepackage{orcidlink}

\begin{document}
\title {Frustration-driven spontaneous Chern insulator on a honeycomb magnet}

\author{Kaushal Kumar Kesharpu\orcidlink{0000-0003-4933-6819}}
\affiliation{Bogoliubov Laboratory of Theoretical Physics, Joint Institute for Nuclear Research, Dubna, Russia}
\email{kesharpu@theor.jinr.ru}
\author{Alvaro Ferraz}
\affiliation{International Institute of Physics - UFRN,
Department of Experimental and Theoretical Physics - UFRN, Natal, Brazil}
\author{ Evgenii A. Kochetov}
\affiliation{Bogoliubov Laboratory of Theoretical Physics, Joint
Institute for Nuclear Research, Dubna, Russia}

\begin{abstract}
We show that strong electron correlations and magnetic frustration can spontaneously stabilize a Chern insulator on a honeycomb lattice. Next-nearest-neighbor antiferromagnetic exchange ($J'$) frustrates the nearest-neighbor ($J$) collinear N\'eel order and favors spiral spin order, while strong on-site repulsion in the large-$U$ limit can fractionalize the electrons into charge and spin degrees of freedom. When these fractionalized quasiparticles hop through the coplanar, counter-rotating spiral spin textures, they acquire a valley-contrasting Berry phase that opens a bulk topological gap with quantized Chern number $|C| = 1$ and chiral edge states. Minimizing the ground-state energy shows that magnetic frustration locks the spiral ordering wavevector $\vec{Q}_{\text{min}}$ into these topological regimes, providing an interaction-driven route to Chern insulators in frustrated honeycomb magnets.
\end{abstract}

\maketitle

\section{Introduction}
\label{sec:introduction}

Chern insulators exhibit a quantized anomalous Hall conductance in the absence of an external magnetic field, driven by a topologically nontrivial electronic band structure \cite{haldane_ModelQuantumHall_PhysRevLett_1988}. Realizing such states requires breaking time-reversal symmetry while opening a bulk energy gap. In most known platforms, these ingredients originate from intrinsic atomic spin-orbit coupling combined with ferromagnetism or external magnetic dopants \cite{vonklitzing_QuantumHallEffect_AnnuRevCondensMatterPhys_2017,chang_ExperimentalObservationQuantum_Science_2013}. Alternatively, strong electron-electron interactions can spontaneously break time-reversal symmetry and drive a Chern insulating state without relying on heavy elements or intrinsic spin-orbit coupling \cite{raghu_TopologicalMottInsulators_PhysRevLett_2008,sun_TopologicalInsulatorsNematic_PhysRevLett_2009}.

Noncollinear and chiral magnetic orders provide a natural route to such interaction-driven topology \cite{martin_ItinerantElectronDrivenChiral_PhysRevLett_2008,ohgushi_SpinAnisotropyQuantum_PhysRevB_2000}. When itinerant electrons hop across a spatially varying spin texture, their spin wave functions accumulate a Berry phase that acts as an emergent magnetic flux \cite{nagaosa_AnomalousHallEffect_RevModPhys_2010}, altering the electronic band topology without spin-orbit coupling. On a honeycomb lattice, competing nearest-neighbor (NN, $J$) and next-nearest-neighbor (NNN, $J'$) antiferromagnetic (AFM) exchange couplings naturally frustrate collinear N\'eel order and stabilize coplanar spiral spin states \cite{fouet_InvestigationQuantum1_EurPhysJB_2001,mulder_SpiralOrderDisorder_PhysRevB_2010}. However, previous studies of spin-textured Chern insulators typically treat the magnetic background as static or externally imposed \cite{ohgushi_SpinAnisotropyQuantum_PhysRevB_2000,hamamoto_QuantizedTopologicalHall_PhysRevB_2015,martin_ItinerantElectronDrivenChiral_PhysRevLett_2008,ishizuka_SpinChiralityInduced_SciAdv_2018,venderbos_MultiQHexagonalSpin_PhysRevB_2016}, leaving open whether strong correlations and magnetic frustration can self-consistently select a spiral ordering wavevector $\vec{Q}_0$ that opens a topological gap.

In this work, we investigate how frustrated magnetism and strong electron correlations cooperate on a honeycomb lattice using the infinite-$U$ $t$--$t'$--$J$--$J'$ model. In this strong-coupling regime, large on-site repulsion enforces a strict no-double-occupancy constraint that separates each electron into a spinless charge carrier and a local spin degree of freedom \cite{wiegmann_SuperconductivityStronglyCorrelated_PhysRevLett_1988,kesharpu_MethodTreatStrongly_JPhysCondensMatter_2025,kesharpu_ProposalRealizingMajorana_PhysRevB_2024,kesharpu_ReentrantTopologicalOrder_PhysRevB_2025,kesharpu_TopologicalHallEffect_PhysRevB_2023,kesharpu_TopologicalHallEffect_PhysRevB_2024}. Treating the spin background as a coplanar, counter-rotating spiral [Fig.~\ref{fig:lattice_bz}(a,c)] with ordering wavevector $\vec{Q}$, we derive an effective two-band electronic Hamiltonian in which the spiral chirality acts as an emergent Haldane flux on the NNN hopping channel. By combining exact Brillouion zone (BZ) Berry curvature calculations and lattice symmetry analysis with total ground-state energy minimization, we map out both the kinematic conditions for a quantized Chern phase and the exchange-coupling regimes where magnetic frustration spontaneously stabilizes it.

The remainder of this paper is organized as follows. In Sec.~\ref{sec:model}, we introduce the honeycomb $t$--$t'$--$J$--$J'$ Hamiltonian and derive the effective two-band quasiparticle dispersion and total energy. Sec.~\ref{sec:topology} studies the topological phase diagram and establishes the energetic stability of the topological spiral ground state due to magnetic interaction. In Sec.~\ref{sec:disc-concl} we discuss the applicability of our Hamiltonian, potential materials and experimental probes and finally summarize our results.

\section{Model and Effective Hamiltonian}
\label{sec:model}
\begin{figure*}[t]
\centering
\includegraphics[width=\textwidth]{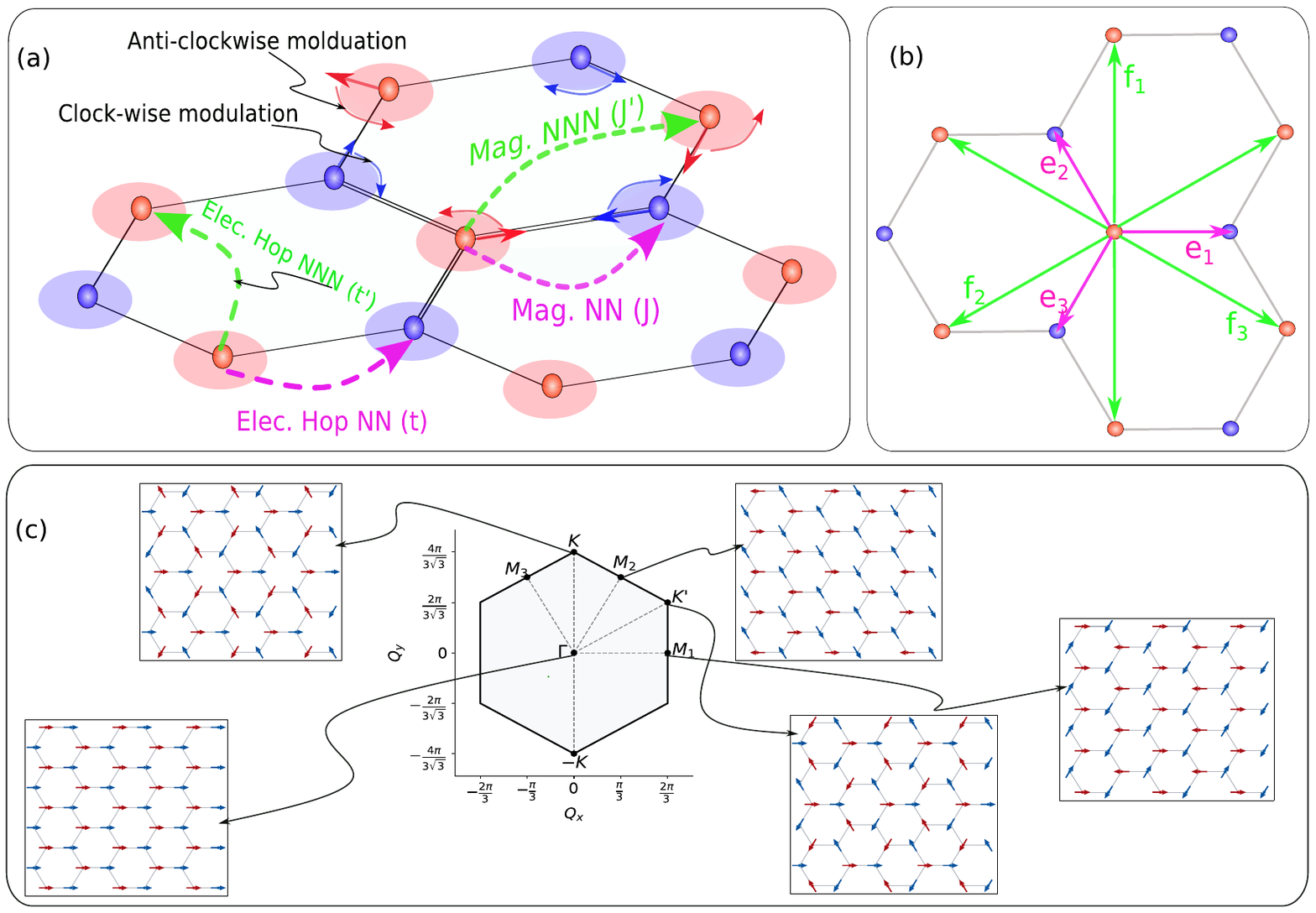}
\caption{\textbf{Honeycomb $t$--$t'$--$J$--$J'$ model and representative counter-rotating spiral spin textures [Color online]:}
\textbf{(a)} Schematic of the bipartite honeycomb lattice composed of sublattice $A$ (red sites) and sublattice $B$ (blue sites), illustrating nearest-neighbor (NN, $t$) and next-nearest-neighbour (NNN, $t'$) electron hopping channels alongside NN ($J$) and NNN ($J'$) AFM magnetic interactions. In the counter-rotating spiral case, the in-plane spin angles wind with opposite chiralities on the two sublattices: anti-clockwise on sublattice $A$ ($\vec{Q}_A = \vec{Q}$) and clockwise on sublattice $B$ ($\vec{Q}_B = -\vec{Q}$). 
\textbf{(b)} Real-space bond geometry showing the three nearest-neighbor intersublattice vectors $\vec{e}_{1,2,3}$ (magenta arrows) and three NNN intrasublattice vectors $\vec{f}_{1,2,3}$ (green arrows). 
\textbf{(c)} First BZ in spiral wavevector space $(Q_x, Q_y)$ with high-symmetry points $\Gamma$, $\pm K$, $K'$, and $M_{1,2,3}$, surrounded by the real-space coplanar spin configurations realized at five representative wavevectors: uniform collinear ferromagnetic order at $\Gamma$ (bottom left), counter-rotating $120^\circ$ spiral order at $K$ (top left) and $K'$ (bottom center), and collinear stripe-like orders at $M_2$ (top right) and $M_1$ (center right).}
\label{fig:lattice_bz}
\end{figure*}

We consider strongly correlated electrons on a two-dimensional honeycomb lattice consisting of two interpenetrating triangular sublattices, $A$ and $B$ [Fig.~\ref{fig:lattice_bz}(a,b)]. In the strong-coupling limit where the on-site Coulomb repulsion $U$ far exceeds the electronic bandwidth, doubly occupied sites are projected out of the Hilbert space. The low-energy physics is then governed by the infinite-$U$ $t$--$t'$--$J$--$J'$ Hamiltonian,
\begin{equation}
H = H_{\mathrm{NN}} + H_{\mathrm{NNN}} + H_J
+ \mu_A \sum_{i\in A,\sigma} \tilde{c}^{\dagger}_{i\sigma}\tilde{c}_{i\sigma}
+ \mu_B \sum_{i\in B,\sigma} \tilde{c}^{\dagger}_{i\sigma}\tilde{c}_{i\sigma},
\label{1.1}
\end{equation}
where $H_{\mathrm{NN}}$ and $H_{\mathrm{NNN}}$ describe nearest-neighbor (NN) and NNN (NNN) electron hopping, $H_J$ accounts for AFM superexchange interactions, and $\mu_{A,B}$ denote the sublattice on-site potentials.

Explicitly, the NN intersublattice and NNN intrasublattice hopping terms read
\begin{equation}
H_{\mathrm{NN}} = t \sum_{\langle ij \rangle \sigma} \tilde{c}^{\dagger}_{i\sigma}\tilde{c}_{j\sigma} + \mathrm{H.c.},
\label{1.1a}
\end{equation}
\begin{equation}
H_{\mathrm{NNN}} = t' \sum_{\langle\langle ij \rangle\rangle \sigma} \tilde{c}^{\dagger}_{i\sigma}\tilde{c}_{j\sigma} + \mathrm{H.c.},
\label{1.1b}
\end{equation}
where $t$ and $t'$ are the NN and NNN hopping amplitudes, and $\langle ij \rangle$ and $\langle\langle ij \rangle\rangle$ denote sums over NN and NNN pairs, respectively. Setting the lattice constant $a = 1$, the three NN intersublattice bond vectors are $\vec{e}_1 = (1,0)$, $\vec{e}_2 = (-1/2, \sqrt{3}/2)$, and $\vec{e}_3 = (-1/2, -\sqrt{3}/2)$, while the three NNN intrasublattice bond vectors are $\vec{f}_1 = (0, \sqrt{3})$, $\vec{f}_2 = (-3/2, -\sqrt{3}/2)$, and $\vec{f}_3 = (3/2, -\sqrt{3}/2)$ [Fig.~\ref{fig:lattice_bz}(b)]. The no-double-occupancy (NDO) constraint is enforced via the projected electron operators
\begin{equation}
\tilde{c}_{i\sigma} = c_{i\sigma}(1 - n_{i,-\sigma}),
\label{proj_op}
\end{equation}
which annihilate an electron of spin $\sigma$ at site $i$ only when no opposite-spin electron ($-\sigma$) is present. Together with the local spin and charge operators, these projected operators close under the doubly graded $su(2|1)$ superalgebra \cite{wiegmann_SuperconductivityStronglyCorrelated_PhysRevLett_1988,ferraz_EffectiveActionStrongly_NuclearPhysicsB_2011}.

The magnetic interaction is given by
\begin{equation}
H_J = J \sum_{\langle ij \rangle} \vec{\mathcal{S}}_i \cdot \vec{\mathcal{S}}_j + J' \sum_{\langle\langle ij \rangle\rangle} \vec{\mathcal{S}}_i \cdot \vec{\mathcal{S}}_j,
\label{H_exchange}
\end{equation}
where $|J|, J' > 0$ are the NN and NNN exchange couplings and $\vec{\mathcal{S}}_i = \frac{1}{2}\sum_{\alpha\beta} \tilde{c}^{\dagger}_{i\alpha}\vec{\tau}_{\alpha\beta}\tilde{c}_{i\beta}$ is the local spin operator (with $\vec{\tau}$ denoting the Pauli matrices). The last two terms in Eq.~(\ref{1.1}) specify the sublattice on-site potentials, $\mu_A = \mu/2 + M$ and $\mu_B = \mu/2 - M$, where $\mu$ is the chemical potential and $M$ is a staggered potential that breaks inversion symmetry between the $A$ and $B$ sublattices. Because every term in Eq.~(\ref{1.1}) respects time-reversal symmetry, any topological phase must arise from spontaneous time-reversal symmetry breaking in the spin sector.

To enforce the NDO constraint analytically, we employ the $su(2|1)$ coherent-state representation (detailed in Appendix~\ref{app:tJ_model})~\cite{kesharpu_ProposalRealizingMajorana_PhysRevB_2024,kesharpu_MethodTreatStrongly_JPhysCondensMatter_2025,kesharpu_ReentrantTopologicalOrder_PhysRevB_2025,kesharpu_TopologicalHallEffect_PhysRevB_2023,kesharpu_TopologicalHallEffect_PhysRevB_2024}, which fractionalizes each electron into a spinless fermion $\xi_i$ carrying the electric charge and a local spin orientation parameterized on the Bloch sphere. By $SU(2)$ spin-rotation invariance, a coplanar spiral state may be oriented within the $(x,y)$ spin plane without loss of generality, while gapped out-of-plane amplitude fluctuations can be integrated out at low energies~\cite{kesharpu_ProposalRealizingMajorana_PhysRevB_2024,kesharpu_MethodTreatStrongly_JPhysCondensMatter_2025}. This leaves the planar spin angle $\theta_i$ as the active collective variable, reducing the hopping terms in Eqs.~(\ref{1.1a}) and~(\ref{1.1b}) to
\begin{equation}
H_{\mathrm{NN}} = \frac{t}{2} \sum_{\langle ij \rangle} \xi_i\bar{\xi}_j \left(1 + e^{i(\theta_j - \theta_i)}\right) + \mathrm{H.c.},
\label{1.2}
\end{equation}
\begin{equation}
H_{\mathrm{NNN}} = \frac{t'}{2} \sum_{\langle\langle ij \rangle\rangle} \xi_i\bar{\xi}_j \left(1 + e^{i(\theta_j - \theta_i)}\right) + \mathrm{H.c.}
\label{1.3}
\end{equation}
Physically, the phase factor $\frac{1}{2}(1 + e^{i(\theta_j - \theta_i)})$ captures the spin overlap between sites $i$ and $j$, maximizing hopping when neighboring spins align and suppressing it as they cant apart.

In frustrated $J$--$J'$ honeycomb magnets, NNN AFM exchange ($J'$) frustrates collinear order while preserving a uniform local moment, naturally stabilizing coplanar spiral states that relieve intralattice frustration and minimize interlattice exchange energy~\cite{fouet_InvestigationQuantum1_EurPhysJB_2001,mulder_SpiralOrderDisorder_PhysRevB_2010,oitmaa_PhaseDiagram1_PhysRevB_2011}. Accordingly, we model the magnetic background as a counter-rotating planar spiral in which the spin angle winds linearly in opposite directions on the two sublattices, $\theta_{i\in A} = \vec{Q}\cdot\vec{R}_i$ and $\theta_{j\in B} = -\vec{Q}\cdot\vec{R}_j$ ($\vec{Q}_A = \vec{Q}$, $\vec{Q}_B = -\vec{Q}$), where $\vec{Q}$ acts as a soft collective wavevector determined by minimizing the ground-state energy. From a symmetry standpoint, opposite winding on the $A$ and $B$ sublattices breaks time-reversal symmetry while preserving spatial inversion symmetry at $M = 0$---the exact symmetry conditions required to generate an effective Haldane flux with opposite signs on the two sublattices \cite{haldane_ModelQuantumHall_PhysRevLett_1988}. By contrast, a co-rotating spiral ($\vec{Q}_A = \vec{Q}_B$) imparts the same phase winding to both sublattices and leaves the Dirac points gapless.

Substituting $\theta_i = \vec{Q} \cdot \vec{R}_i$ on sublattice $A$ and $\theta_j = -\vec{Q} \cdot \vec{R}_j$ on sublattice $B$ into Eqs.~(\ref{1.2})--(\ref{1.3}) and transforming to momentum space via $\xi_{i\alpha} = N^{-1/2}\sum_{\vec{k}} e^{i\vec{k}\cdot\vec{R}_i} f_{\vec{k}\alpha}$ ($\alpha = A, B$), the electronic Hamiltonian reduces to a $2\times 2$ matrix in sublattice space:
\begin{equation}
H_{\mathrm{el}} = \sum_{\vec{k}} (f^{\dagger}_{\vec{k} A},\; f^{\dagger}_{\vec{k} B})
\begin{pmatrix}
h_{\vec{Q}} + \mu_A & g_{\vec{Q}} \\
\bar{g}_{\vec{Q}} & h_{-\vec{Q}} + \mu_B
\end{pmatrix}
\begin{pmatrix}
f_{\vec{k} A} \\
f_{\vec{k} B}
\end{pmatrix}.
\label{h_mom}
\end{equation}
Here, we define the NNN structure factor
\begin{equation}
h_{\vec{Q}} = t'\sum_{a=1}^{3} \left[\cos(\vec{f}_a \cdot \vec{k}) + \cos(\vec{f}_a \cdot (\vec{k}+\vec{Q}))\right],
\label{h_struct}
\end{equation}
and the NN structure factor
\begin{equation}
g_{\vec{Q}} = \frac{t}{2}\sum_{a=1}^{3} \left(e^{i\vec{e}_a \cdot \vec{k}} + e^{i\vec{e}_a \cdot (\vec{k}+\vec{Q})}\right).
\label{g_struct}
\end{equation}
Expressing Eq.~(\ref{h_mom}) in the sublattice Pauli basis ($\sigma_0$ and $\vec{\sigma} = (\sigma_x, \sigma_y, \sigma_z)$) yields the effective two-band Bloch Hamiltonian:
\begin{equation}
H_{\vec{k}} = d_0(\vec{k})\sigma_0 + \vec{d}(\vec{k})\cdot\vec{\sigma},
\label{1.4}
\end{equation}
where 
\begin{align}
d_0(\vec{k}) &= \frac{1}{2}\left(h_{\vec{Q}} + h_{-\vec{Q}} + \mu\right), \nonumber \\
d_x(\vec{k}) &= \operatorname{Re}\,g_{\vec{Q}}, \qquad
d_y(\vec{k}) = -\operatorname{Im}\,g_{\vec{Q}}, \nonumber \\
d_z(\vec{k}) &= \frac{1}{2}\left(h_{\vec{Q}} - h_{-\vec{Q}} + 2M\right),
\label{d_vec}
\end{align}
using $\mu_A + \mu_B = \mu$ and $\mu_A - \mu_B = 2M$. Diagonalizing Eq.~(\ref{1.4}) directly gives the two quasiparticle energy bands:
\begin{equation}
\mathcal{E}_{\pm}(\vec{k};\vec{Q}) = d_0(\vec{k}) \pm |\vec{d}(\vec{k})|,
\label{1.7}
\end{equation}
with $|\vec{d}(\vec{k})| = \sqrt{d_x^2 + d_y^2 + d_z^2}$.

To determine the optimal spiral wavevector $\vec{Q}_0$ that minimizes the energy of the system, we combine the occupied electronic band energy from Eq.~(\ref{1.7}) with the classical expectation value of the magnetic exchange interaction in Eq.~(\ref{H_exchange}). At half filling, the total ground-state energy per unit cell takes the explicit form
\begin{widetext}
\begin{equation}
E_{\mathrm{tot}}(\vec{Q}) = \frac{1}{N_{s}} \sum_{\vec{k} \in \mathrm{BZ}} \sum_{\alpha = \pm} \mathcal{E}_{\alpha}(\vec{k}; \vec{Q})\,\Theta\!\left(-\mathcal{E}_{\alpha}(\vec{k}; \vec{Q})\right)
+ \frac{J}{4}\sum_{a=1}^{3} \cos(\vec{e}_a \cdot \vec{Q})
+ \frac{J'}{2}\sum_{a=1}^{3} \cos(\vec{f}_a \cdot \vec{Q}),
\label{E_tot}
\end{equation}
\end{widetext}
where $\Theta(x)$ is the Heaviside step function restricting the integration to occupied states below the Fermi level.

\section{Topological Phase and Energetic Stability}
\label{sec:topology}

\begin{figure}[tbh]
\centering
\includegraphics[width=0.98\columnwidth]{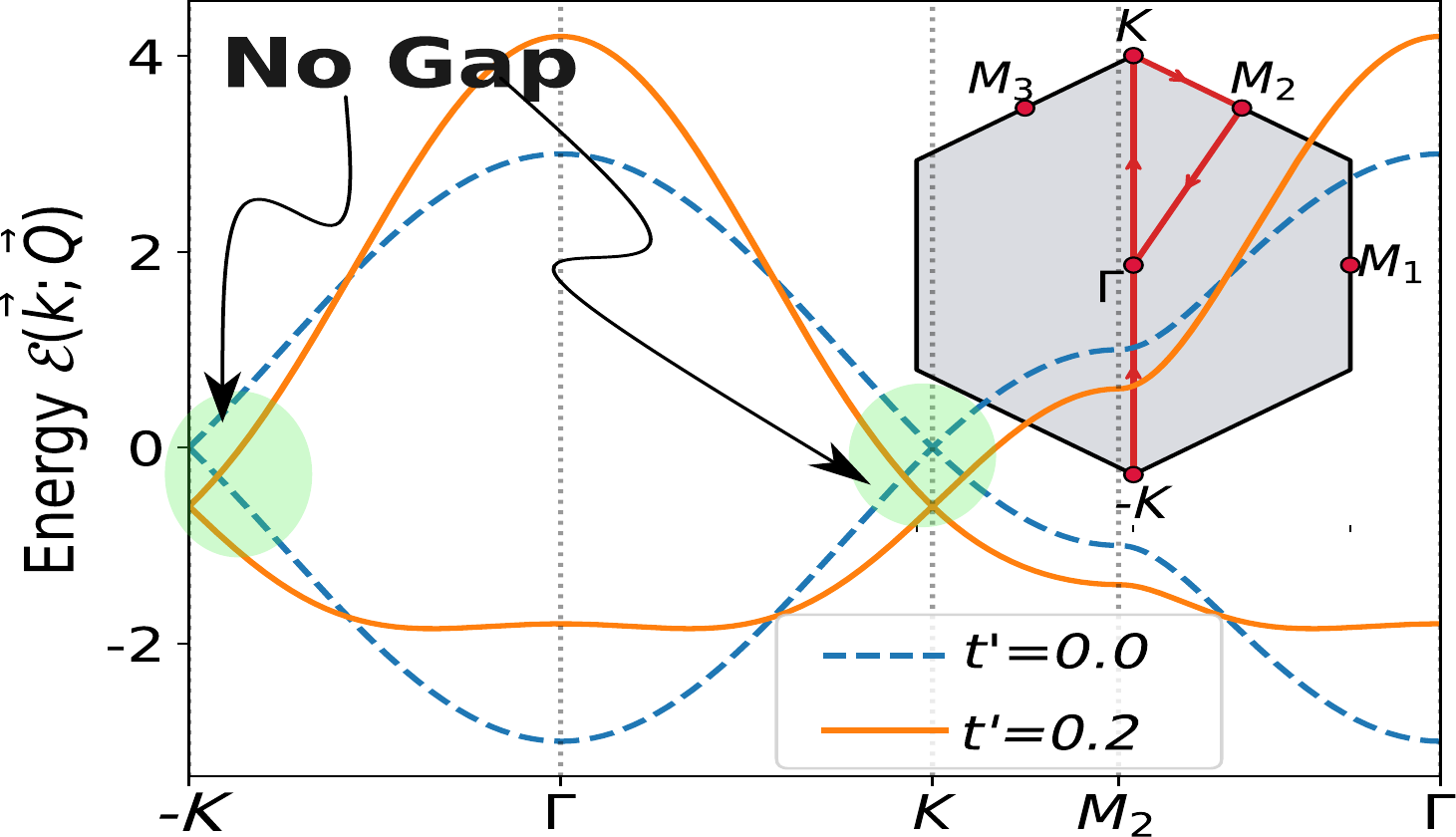}
\caption{\textbf{Gapless Dirac semimetal baseline in the unmodulated, inversion-symmetric limit ($\vec{Q} = 0$, $M = 0$, and $\mu = 0$) [Color online]:}
Quasiparticle energy dispersion $\mathcal{E}_{\pm}(\vec{k}; \vec{Q} = 0)$ (in units of $t$) plotted along the high-symmetry contour $-K$--$\Gamma$--$K$--$M_2$--$\Gamma$ for vanishing ($t' = 0.0$, dashed blue curves) and finite ($t' = 0.2$, solid orange curves) NNN hopping. In the absence of spiral spin modulation and staggered sublattice potential, the valence and conduction bands touch linearly at the BZ corners $\pm K$ (green shaded circles), leaving the spectrum gapless and topologically trivial. Introducing a finite $t'$ breaks particle-hole symmetry and shifts the Dirac crossing energy from $0$ to $-3t'$ without opening a bulk gap. Inset: First BZ of the honeycomb lattice showing the high-symmetry points $\Gamma$, $\pm K = (0, \pm 4\pi/(3\sqrt{3}))$, and $M_{1,2,3}$, with red arrows tracing the momentum path used in the main plot.}
\label{fig:dirac_gapless}
\end{figure}

To see how a topological gap emerges from the correlated spin background, we first examine the inversion-symmetric limit with uniform ferromagnetic alignment ($\vec{Q} = 0$ and $M = 0$). In this limit, $h_{\vec{Q}} = h_{-\vec{Q}}$, so the mass component $d_z(\vec{k})$ in Eq.~(\ref{d_vec}) vanishes identically across the BZ, and the off-diagonal hopping amplitude in Eq.~(\ref{1.7}) reduces to $|g_{\vec{Q}=0}| = t\left|\sum_{a=1}^{3} e^{i\vec{e}_a \cdot \vec{k}}\right|$. At the BZ corners $\pm \vec{K}_0 = (0, \pm 4\pi/(3\sqrt{3}))$, where $\vec{e}_1 \cdot \vec{K}_0 = 0$ and $\vec{e}_{2,3} \cdot \vec{K}_0 = \pm 2\pi/3$, this sum vanishes:
\begin{equation}
g(\pm\vec{K}_0; \vec{Q}=0) = t\left(1 + e^{i2\pi/3} + e^{-i2\pi/3}\right) = 0.
\label{dirac_touch}
\end{equation}
Consequently, without spiral spin modulation or sublattice asymmetry, the two quasiparticle bands touch linearly at the Dirac points $\pm\vec{K}_0$ at energy $\mathcal{E}_{\pm}(\pm\vec{K}_0; 0) = \frac{\mu}{2} - 3t'$, forming a gapless, topologically trivial Dirac semimetal [Fig.~\ref{fig:dirac_gapless}].

For nonzero $\vec{Q}$ and sublattice potential $M$ the gap is open. In this case whether the system is topological or trivial is shown by non-zero Chern number $C$ found by integrating lower occupied Berry curvature $\Omega_-(\vec{k})$ over the BZ:
\begin{equation}
C = \frac{1}{2\pi} \int_{\mathrm{BZ}} d^2 k \, \Omega_-(\vec{k}),
\label{chern_number}
\end{equation}
where the Berry curvature of the two-band Hamiltonian~(\ref{1.4}) takes the standard form
\begin{equation}
\Omega_-(\vec{k}) = \frac{1}{2|\vec{d}(\vec{k})|^3} \, \vec{d}(\vec{k}) \cdot \left( \frac{\partial \vec{d}(\vec{k})}{\partial k_x} \times \frac{\partial \vec{d}(\vec{k})}{\partial k_y} \right).
\label{berry_curvature}
\end{equation}

\begin{figure*}[t]
\centering
\includegraphics[width=\textwidth]{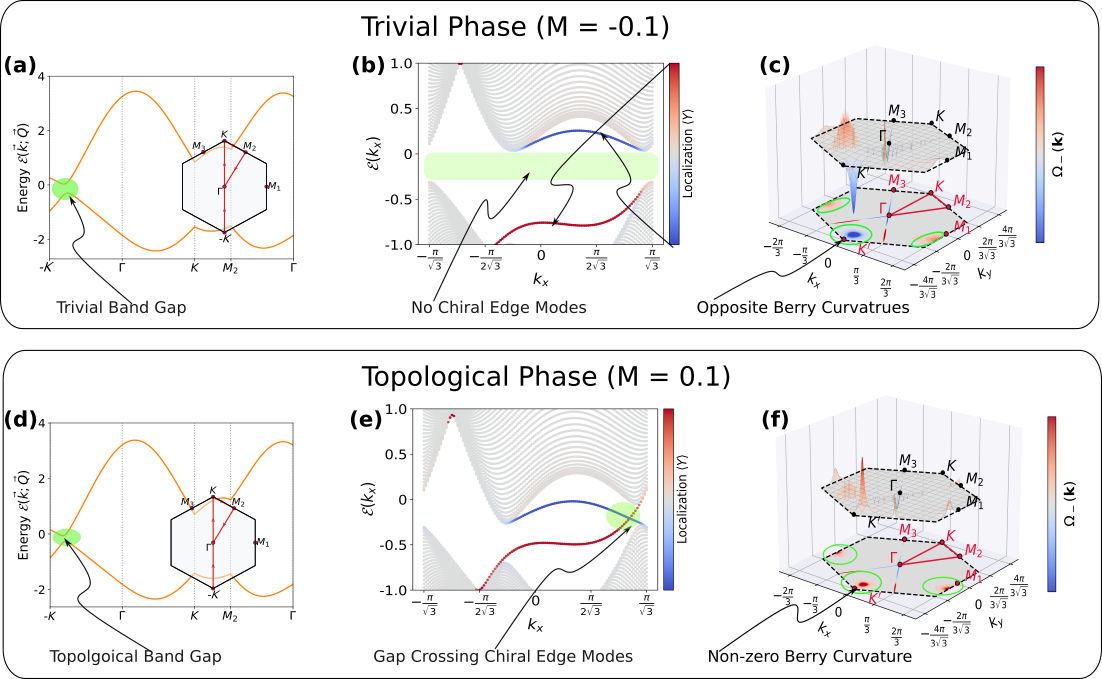}
\caption{\textbf{Transition from a trivial insulator to a self-organized topological Chern phase [Color online]:} 
Comparison of bulk band structure, nanoribbon edge states, and momentum-space Berry curvature across the topological phase transition on a honeycomb lattice for NNN hopping $t' = 0.2t$, spiral wavevector $\vec{Q} = (\pi/3, 0)$, and chemical potential $\mu = 0$. 
\textbf{(a)--(c) Trivial insulating phase ($M = -0.1t$).} 
\textbf{(a)} Bulk quasiparticle dispersion along the high-symmetry path $-K$--$\Gamma$--$K$--$M_2$--$\Gamma$ (inset), showing an inverted-symmetry-broken band gap near $-K$ (green highlight) where the staggered sublattice potential $M$ dominates over the spiral-induced Dirac mass. 
\textbf{(b)} Energy spectrum of a zigzag nanoribbon finite along the $y$ direction ($N_y = 40$ unit cells) and periodic along $x$, colored by real-space wave-function localization along $y$ (red and blue denote opposite edges). The bulk gap (green shaded region) remains completely devoid of gap-crossing edge states. 
\textbf{(c)} Distribution of the lower-band Berry curvature $\Omega_-(\vec{k})$ across the first BZ (upper sheet) and its contour projection (lower plane). Sharp Berry curvature peaks of opposite signs appear in BZ points, canceling upon BZ integration to yield a vanishing Chern number ($C = 0$). 
\textbf{(d)--(f) Topological Chern phase ($M = 0.1t$).} 
\textbf{(d)} Bulk dispersion showing the reopened topological gap near $-K$ (green highlight) once the spiral modulation overcomes the staggered potential. 
\textbf{(e)} Corresponding nanoribbon spectrum ($N_y = 40$), revealing a pair of counter-propagating chiral edge modes (red and blue branches) that traverse the bulk gap (green highlight) and connect the valence and conduction bands. 
\textbf{(f)} Berry curvature distribution $\Omega_-(\vec{k})$, where both valleys carry Berry curvature of the same sign, integrating to a quantized Chern number $C = -1$ (or $+1$, depending on spiral chirality).}
\label{fig:trivial_vs_topo}
\end{figure*}

To illustrate the interplay between the staggered potential $M$ and the spiral spin modulation $\vec{Q}$, Fig.~\ref{fig:trivial_vs_topo} contrasts the trivial and topological regimes for $t' = 0.2t$, $\vec{Q} = (\pi/3, 0)$, and $\mu = 0$. When $M = -0.1t$, the sublattice asymmetry outweighs the spiral-induced mass term, driving the system into a trivial insulating state [Figs.~\ref{fig:trivial_vs_topo}(a)--\ref{fig:trivial_vs_topo}(c)]. The bulk dispersion exhibits a trivial band gap near $-K$ [Fig.~\ref{fig:trivial_vs_topo}(a)], the spectrum of a zigzag ribbon spanning $N_y = 40$ unit cells along $y$ shows detached edge states pinned near the bulk band edges, leaving the bulk gap completely empty [Fig.~\ref{fig:trivial_vs_topo}(b)]. The corresponding Berry curvature $\Omega_-(\vec{k})$ displays pronounced peaks of opposite signs in BZ [Fig.~\ref{fig:trivial_vs_topo}(c)], so their contributions cancel over the BZ and yield $C = 0$. Increasing $M$ to $0.1t$ reverses the relative sign of the Dirac masses between the two valleys and drives a topological transition [Figs.~\ref{fig:trivial_vs_topo}(d)--\ref{fig:trivial_vs_topo}(f)]. The bulk dispersion shows a finite gap near $-K$ [Fig.~\ref{fig:trivial_vs_topo}(d)], the nanoribbon spectrum now hosts two chiral edge branches localized on opposite boundaries that bridge the bulk gap [Fig.~\ref{fig:trivial_vs_topo}(e)]. Consistently, the Berry curvature peaks carry the same sign across the BZ [Fig.~\ref{fig:trivial_vs_topo}(f)], integrating to a quantized Chern number $|C| = 1$.

\begin{figure*}[t]
\centering
\includegraphics[width=\textwidth]{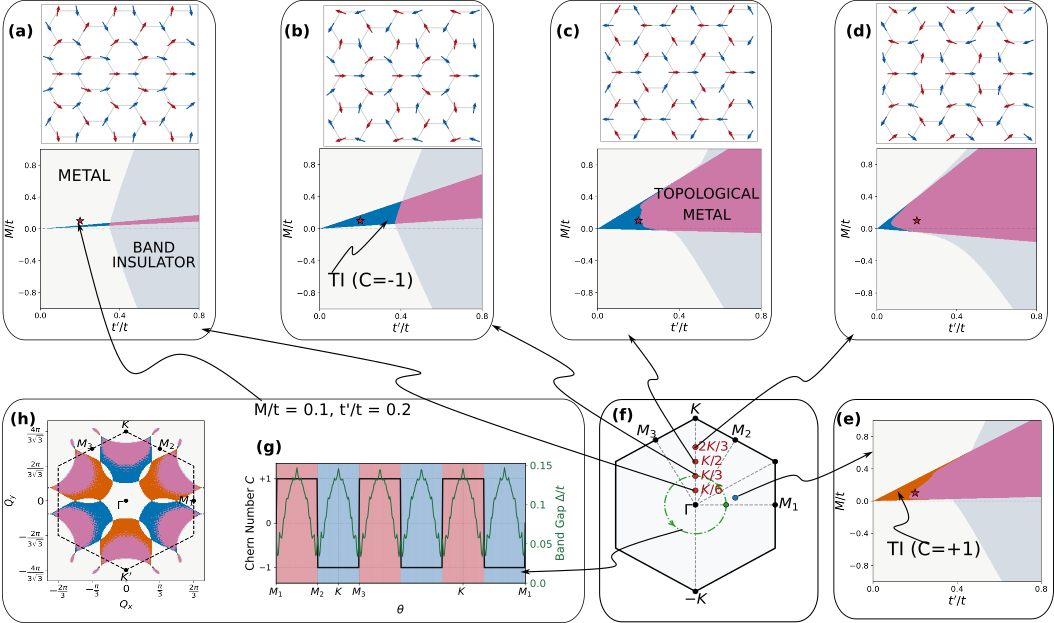}
\caption{\textbf{Evolution of topological phases across spiral wavevectors $\vec{Q}$ and $(t'/t, M/t)$ parameter space [Color online]:}
\textbf{(a)--(e)} Real-space counter-rotating spiral spin textures on the $A$ (red arrows) and $B$ (blue arrows) sublattices (top subpanels) and corresponding electronic phase diagrams in the $(t'/t, M/t)$ plane (bottom subpanels) for wavevectors sampled along the $\Gamma$--$K$ high-symmetry path in \textbf{(f)}: \textbf{(a)} $\vec{Q} = \vec{K}/6$, \textbf{(b)} $\vec{Q} = \vec{K}/3$, \textbf{(c)} $\vec{Q} = \vec{K}/2$, \textbf{(d)} $\vec{Q} = 2\vec{K}/3$, and \textbf{(e)} $\vec{Q} = \vec{M_{1}}/2 + (0.0, 0.2) $. As $|\vec{Q}|$ increases from $\Gamma$ toward $K$, the topological insulator wedges with quantized Chern numbers $C = -1$ (blue) and $C = +1$ (orange) progressively expand out of the trivial band-insulator region (light gray), bounded by the direct gap-closing lines before entering the metallic (dark gray) and topological-metal (magenta, indirect gap closed) regimes at larger $|t'/t|$. The red star marks the representative benchmark point $(t'/t = 0.2, M/t = 0.1)$, which crosses from the trivial insulator at $\vec{Q} = \vec{K}/6$ into the $C = -1$ topological insulator at $\vec{Q} = \vec{K}/3$ and $\vec{K}/2$, the topological metal at $2\vec{K}/3$.
\textbf{(f)} First BZ showing the sampled wavevectors along $\Gamma$--$K$ (red dots) and a circular wavevector contour of constant radius $|\vec{Q}| = |\vec{K}|/3$ parameterized by azimuthal angle $\theta$ (green dashed circle).
\textbf{(g)} Chern number $C$ (black line, left axis) and direct band gap $\Delta/t$ (green curve, right axis) along the circular contour $|\vec{Q}| = |\vec{K}|/3$ as a function of $\theta$ for $t'/t = 0.2$ and $M/t = 0.1$. Sweeping $\theta$ around the BZ drives six periodic topological transitions between $C = +1$ (light orange-shaded sectors) and $C = -1$ (light blue-shaded sectors), with the indirect gap closing ($\Delta = 0$) precisely at the mirror-symmetric $\Gamma$--$M_{1,2,3}$ crossings.
\textbf{(h)} Global topological phase map across the full $\vec{Q}$-space BZ at $(t'/t = 0.2, M/t = 0.1)$, displaying the six-fold symmetric pattern of $C = +1$ (orange) and $C = -1$ (blue) topological insulating regions, topological metallic regions (magenta), and trivial insulating corridors (white) pinned along the $\Gamma$--$M_{1,2,3}$ lines.}
\label{fig:phase_diagrams}
\end{figure*}

For the complete picture of phase diagram we first define two parameter the direct band gap
$$\Delta = \min_{\vec{k}} \left[ \mathcal{E}_{+}(\vec{k}; \vec{Q}) - \mathcal{E}_{-}(\vec{k}; \vec{Q}) \right],$$
and indirect bandgap
$$\Delta_{\text{ind}} = \min_{\vec{k}} \left[ \mathcal{E}_{+} (\vec{k}; \vec{Q}) \right] - \min_{\vec{k}} \left[ \mathcal{E}_{-} (\vec{k}; \vec{Q}) \right].$$
If $\Delta<0$ then the phase is metallic. If $\Delta>0$ but $\Delta_{\text{ind}}<0$ then the phase is indirect metal. However along with this if the Chern number is non-zero $C = \pm 1$ then the phase will be topological metal. If both direct gap $\Delta > 0$ and indirect gap $\Delta_{\text{ind}} > 0$ then the phase is insulator; for $C = \pm 1$ the phase is topological insulator, and for $C =0$ the phase is trivial band insulator.

To determine how the spiral pitch governs the electronic topology, Fig.~\ref{fig:phase_diagrams} tracks the competition between the spiral-induced Haldane mass, the staggered sublattice potential $M$, and the NNN hopping $t'$ across the BZ. Along the $\Gamma$--$K$ path [Figs.~\ref{fig:phase_diagrams}(a)--\ref{fig:phase_diagrams}(e)], the topological phase boundaries are set by a direct competition between two opposing mass-generating mechanisms: the chiral spin texture favors a topological gap, whereas the inversion-breaking potential $M$ favors a trivial band insulator. At small spiral wavevectors ($\vec{Q} = \vec{K}/6$), the spin rotation between neighboring sites is gradual, generating only a weak effective Haldane flux that restricts the $C = - 1$ Chern insulating wedges to a narrow region near $M = 0$ [Fig.~\ref{fig:phase_diagrams}(a)]. Increasing $|\vec{Q}|$ toward $\vec{K}/3$ and $\vec{K}/2$ strengthens the scalar spin chirality on the NNN bonds and substantially broadens the topological insulating domains [Figs.~\ref{fig:phase_diagrams}(b) and \ref{fig:phase_diagrams}(c)]. At larger $|t'/t|$, however, the renormalized band tilts the quasiparticle bands until the indirect band gap closes, converting the Chern insulator into a topological metal (where the lower band retains a nonzero Chern number despite Fermi-surface pockets) and eventually into a trivial metal. Tracing the parameter set $(t'/t = 0.2, M/t = 0.1)$ along $\Gamma$--$K$ highlights this evolution: as $|\vec{Q}|$ grows, the system transitions from a trivial insulator ($\vec{K}/6$) into a $C = -1$ Chern insulator ($\vec{K}/3, \vec{K}/2$), passes through an intermediate topological metallic regime ($2\vec{K}/3$). Along the symmetric line $\Gamma - M_{1,2,3}$ the topological phase is always absent, however away from this high symmetric line a gapped Chern phase at $\vec{Q} = \vec{M_{1}} + (0.0, 0.2)$ appears due to Berry curvature disbalance [Fig.~\ref{fig:phase_diagrams}(e); also see Sec. \ref{sec:disc-concl}].

Rotating the spiral wavevector around the BZ reveals a pronounced six-fold anisotropy [Figs.~\ref{fig:phase_diagrams}(g) and \ref{fig:phase_diagrams}(h)]. Along the circular contour $|\vec{Q}| = |\vec{K}|/3$, the system alternates between $C = +1$ and $C = -1$ insulating sectors separated by direct gap closings ($\Delta = 0$) whenever $\vec{Q}$ crosses the $\Gamma$--$M_{1,2,3}$ axes. Physically, when $\vec{Q}$ lies along a $\Gamma$--$M$ line, the spiral texture preserves a lattice mirror symmetry that maps the two shifted Dirac cones into one another with identical scalar spin chirality, forcing their Berry curvatures to cancel ($C = 0$). Across the full $\vec{Q}$-space BZ, this symmetry constraint carves the topological phase into six distinct $C = \pm 1$ petals separated by trivial corridors along $\Gamma$--$M_{1,2,3}$.

\begin{figure*}[tbh]
\centering
\includegraphics[width=\textwidth]{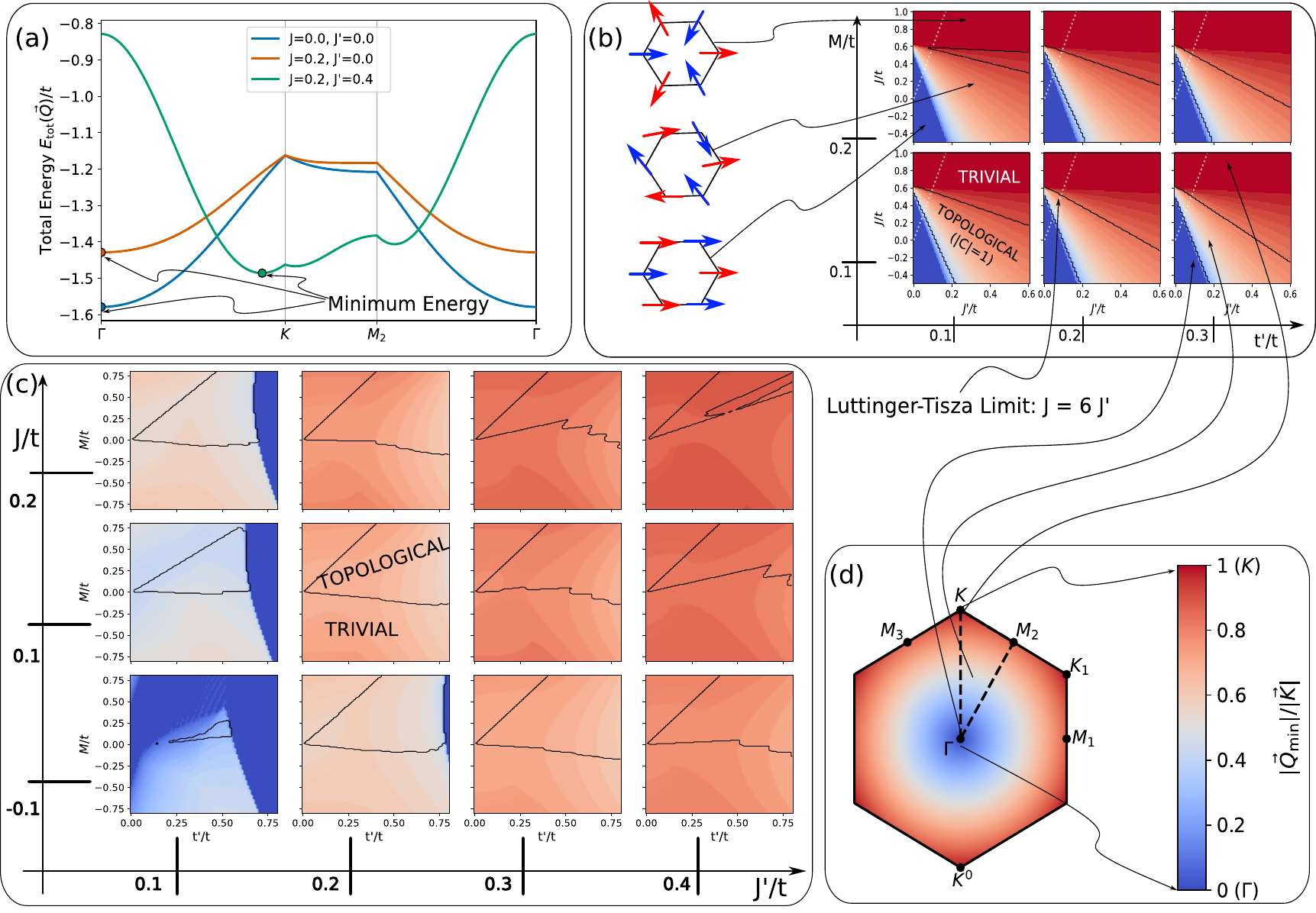}
\caption{\textbf{Energetic selection of the spiral ordering wavevector $\vec{Q}_{\min}$ and self-consistent topological phase diagrams [Color online]:}
\textbf{(a)} Total ground-state energy per unit cell $E_{\mathrm{tot}}(\vec{Q})/t$ along the high-symmetry contour $\Gamma$--$K$--$M_2$--$\Gamma$ at $(t'/t = 0.2, M/t = 0.1)$ for $(J/t, J'/t) = (0.0, 0.0)$ (blue), $(0.2, 0.0)$ (orange), and $(0.2, 0.4)$ (green). Arrows mark the global energy minima: while $J' = 0$ pins the ground state to the uniform collinear state at $\Gamma$ ($\vec{Q}_{\min} = 0$), introducing AFM NNN exchange ($J'/t = 0.4$) shifts the global minimum into the interior of the Brillouin zone along $\Gamma$--$K$.
\textbf{(b)} Ground-state wavevector magnitude $|\vec{Q}_{\min}|/|\vec{K}|$ in the $(J'/t, J/t)$ exchange plane across $t'/t \in \{0.1, 0.2, 0.3\}$ (columns) and $M/t \in \{0.1, 0.2\}$ (rows), obtained by minimizing $E_{\mathrm{tot}}(\vec{Q})$ over the $\pi/6$ irreducible Brillouin-zone wedge in \textbf{(d)}. Solid black curves bound the quantized Chern insulator phase ($|C| = 1$) separating it from the topologically trivial regimes ($C = 0$), while the white dashed line indicates the classical Luttinger--Tisza threshold ($J = 6J'$) of the localized $t = 0$ Heisenberg limit. Left insets illustrate the real-space spin configurations across the three magnetic regimes: uniform ferromagnetic alignment at $\Gamma$ (bottom), incommensurate counter-rotating spiral order at intermediate $|\vec{Q}_{\min}|$ (middle), and commensurate $2\pi/3$ counter-rotating spiral order at $K$ (top).
\textbf{(c)} Ground-state wavevector magnitude $|\vec{Q}_{\min}|/|\vec{K}|$ mapped across the $(t'/t, M/t)$ plane for $J/t \in \{-0.1, 0.1, 0.2\}$ (rows) and $J'/t \in \{0.1, 0.2, 0.3, 0.4\}$ (columns), overlaid with the topological phase boundaries (solid black curves).
\textbf{(d)} First Brillouin zone color scale mapping $|\vec{Q}_{\min}|/|\vec{K}|$ from $\Gamma$ ($0$, dark blue) to $K$ ($1$, dark red), showing the high-symmetry points $\Gamma$, $K$, $K_1$, $K^0$, $M_{1,2,3}$, and the $\pi/6$ irreducible wedge ($\Gamma$--$K$--$M_2$, black dashed triangle).}
\label{fig:phase_Jp_J}
\end{figure*}

To determine whether the topological spiral states mapped in Fig.~\ref{fig:phase_diagrams} are realized as true thermodynamic ground states, we minimize the total energy per unit cell $E_{\mathrm{tot}}(\vec{Q}) = E_{\mathrm{el}}(\vec{Q}) + E_{\mathrm{mag}}(\vec{Q})$ [Eq.~(\ref{E_tot})] over the $\pi/6$ irreducible wedge ($\Gamma$--$K$--$M_2$) of the first Brillouin zone [Fig.~\ref{fig:phase_Jp_J}(d)]. Fig.~\ref{fig:phase_Jp_J}(a) displays the resulting energy profiles along $\Gamma$--$K$--$M_2$--$\Gamma$ at $(t'/t = 0.2, M/t = 0.1)$. When $J' = 0$, both the electronic kinetic energy and the unfrustrated exchange interaction favor parallel spin alignment at $\Gamma$ ($\vec{Q}_{\min} = 0$), even for moderate AFM coupling ($J/t = 0.2$). Introducing AFM NNN exchange ($J'/t = 0.4$) frustrates this uniform state and shifts the global energy minimum along the $\Gamma$--$K$ axis, avoiding the higher-energy $\Gamma$--$M_2$  path and locking $\vec{Q}_{\min}$ inside the topological petal of Fig.~\ref{fig:phase_diagrams}(h).

Fig.~\ref{fig:phase_Jp_J}(b) maps the ground-state wavevector magnitude $|\vec{Q}_{\min}|/|\vec{K}|$ across the $(J'/t, J/t)$ exchange plane for six representative $(t'/t, M/t)$ parameter sets, with solid black curves marking the topological phase boundaries. In the purely localized honeycomb $J$--$J'$ Heisenberg limit ($t = 0$), coplanar spirals emerge only to the right of the classical Luttinger--Tisza threshold $J'/J = 1/6$ (white dashed line)~\cite{luttinger_TheoryDipoleInteraction_PhysRev_1946,fouet_InvestigationQuantum1_EurPhysJB_2001,mulder_SpiralOrderDisorder_PhysRevB_2010}. Coupling to itinerant electrons substantially enlarges this noncollinear regime~\cite{martin_ItinerantElectronDrivenChiral_PhysRevLett_2008}: electronic kinetic energy gain stabilizes finite-$\vec{Q}$ spirals well to the left of the $J = 6J'$ line and extends them deep into the ferromagnetic nearest-neighbor sector ($J < 0$), confining the collinear ferromagnetic state ($\vec{Q}_{\min} = 0$, dark blue) to small $J'/t$ and $J/t \lesssim 0.4$. Crucially, a broad central band of this incommensurate spiral regime coincides with the quantized $|C| = 1$ topological phase. At larger AFM coupling ($J/t \gtrsim 0.5$), $|\vec{Q}_{\min}|$ saturates near the Brillouin-zone corners ($|\vec{Q}_{\min}| \approx |\vec{K}|$, dark red), realizing a commensurate $120^\circ$ counter-rotating spiral; because the spiral-induced Dirac mass narrows near $\vec{Q} = \vec{K}$ [cf.\ Fig.~\ref{fig:phase_diagrams}(e)], a finite staggered potential $M$ overcomes the topological gap across the upper black boundary and drives the system into a trivial insulator ($C = 0$), an effect that becomes more pronounced as $M/t$ increases from $0.1$ to $0.2$.

Finally, Fig.~\ref{fig:phase_Jp_J}(c) illustrates how the optimal spiral pitch and topological boundaries evolve across the $(t'/t, M/t)$ plane as $J$ and $J'$ vary. At weak exchange ($J/t = -0.1, J'/t = 0.1$, bottom-left panel), the uniform ferromagnetic phase ($\vec{Q}_{\min} = 0$, blue) dominates large $t'/t$ and large $|M|/t$, restricting the self-consistent $|C| = 1$ topological phase to a closed central island where the electronic kinetic energy gain stabilizes a finite-$\vec{Q}$ spiral. Increasing $J'/t$ or $J/t$ progressively eliminates the uniform ferromagnetic region, pushes $|\vec{Q}_{\min}|/|\vec{K}|$ toward the zone boundary (orange-red shading), and expands the quantized $|C| = 1$ wedge across wide regions of $(t'/t, M/t)$ parameter space.

\section{Discussion and Conclusion}
\label{sec:disc-concl}

At the beginning we discuss the validity and approximations of our framework. First, our effective $t$--$t'$--$J$--$J'$ Hamiltonian applies in the strong-coupling Mott limit ($U \gg |t|, |t'|$), where strong on-site repulsion forces NDO and low-energy charge fluctuations are described by coherent spinless quasiparticles ($\xi_i$) near half filling \cite{chao_KineticExchangeInteraction_JPhysCSolidStatePhys_1977,macdonald_fractUExpansionHubbard_PhysRevB_1988,senthil_2GaugeTheory_PhysRevB_2000,sachdev_TopologicalOrderEmergent_RepProgPhys_2018,lee_DopingMottInsulator_RevModPhys_2006}. Rather than restricting $J$ and $J'$ to single-band perturbative values ($4t^2/U$ and $4t'^2/U$), we treat them as independent effective superexchange couplings, as commonly realized in ligand-mediated honeycomb magnets where super-superexchange pathways through nonmagnetic anions independently enhance $J'$~\cite{fouet_InvestigationQuantum1_EurPhysJB_2001,mulder_SpiralOrderDisorder_PhysRevB_2010,oitmaa_PhaseDiagram1_PhysRevB_2011,okumura_NovelSpinLiquidStates_JPhysSocJpn_2010}. Second, we treat the spin background at the classical saddle-point level as a static, coplanar, single-$\vec{Q}$ counter-rotating spiral. This approximation is well justified at low temperatures when magnetic frustration ($J'/J$) stabilizes long-range spiral order and out-of-plane spin fluctuations ($\delta\rho_i$) remain gapped by the exchange stiffness, whereas weak easy-plane anisotropy or interlayer coupling suppresses Mermin--Wagner thermal fluctuations in quasi-two-dimensional crystals \cite{mermin_AbsenceFerromagnetismAntiferromagnetism_PhysRevLett_1966,mulder_SpiralOrderDisorder_PhysRevB_2010}. Near strongly frustrated phase boundaries, however, quantum fluctuations can compete with spiral order and favor dimerized or plaquette valence-bond-solid states \cite{albuquerque_PhaseDiagramFrustrated_PhysRevB_2011,ganesh_DeconfinedCriticalityFrustrated_PhysRevLett_2013}. Finally, we neglect long-range intersite Coulomb repulsion and lattice distortions, assuming a uniform electronic charge density across the unit cell rather than charge-density-wave instabilities.

It should be pointed out that our mechanism is different from conventional Kondo-lattice or double-exchange routes to chiral Chern insulators \cite{martin_ItinerantElectronDrivenChiral_PhysRevLett_2008,ohgushi_SpinAnisotropyQuantum_PhysRevB_2000,anderson_ConsiderationsDoubleExchange_PhysRev_1955,kumar_GatetunableHeavyFermion_PhysRevB_2022}. Those frameworks rely on two distinct electronic subsystems: itinerant conduction electrons coupled via a strong Hund's or Kondo exchange ($J_K \gg t$) to separate localized core spins. By contrast, within the single-band infinite-$U$ $t$--$t'$--$J$--$J'$ model, the same strongly correlated electrons generate both the frustrated local moments and the mobile charge carriers through spin-charge fractionalization. Rather than arising from adiabatic spin alignment to an external Kondo field, the valley-contrasting Berry phase and effective Haldane flux in our system emerge kinematically from the NDO constraint as fractionalized quasiparticles hop across the counter-rotating spiral background. Consequently, this mechanism operates even in single-band or weakly doped Mott systems lacking separate metallic conduction bands.

One of the main questing is, what stabilizes the counter-rotating spiral configuration ($\vec{Q}_A = -\vec{Q}_B$) over a co-rotating spiral ($\vec{Q}_A = \vec{Q}_B$) in realistic honeycomb materials? In a purely localized, isotropic $J$--$J'$ Heisenberg magnet without electronic hopping, co-rotating spirals are favored because they maintain a uniform relative angle across all NN bonds~\cite{fouet_InvestigationQuantum1_EurPhysJB_2001,mulder_SpiralOrderDisorder_PhysRevB_2010}. In correlated honeycomb systems, however, three microscopic mechanisms can stabilize counter-rotating chirality. First, itinerant carriers generate an electronic Peierls-like energy gain: whereas a co-rotating spiral leaves the Dirac cones gapless, the counter-rotating texture opens a bulk topological gap at the Fermi level, lowering the occupied band energy $\mathcal{E}(\vec{k};\vec{Q})$~\cite{martin_ItinerantElectronDrivenChiral_PhysRevLett_2008}. Second, by Moriya's symmetry rules, while inversion symmetry at the midpoint of NN bonds forbids uniform NN Dzyaloshinskii--Moriya (DMI) vectors at $M = 0$, NNN bonds lack an inversion center and naturally permit staggered DMI interactions $\vec{D}_{ij}\cdot(\vec{S}_i \times \vec{S}_j)$ with opposite signs on the $A$ and $B$ sublattices~\cite{owerre_FirstTheoreticalRealization_JPhysCondensMatter_2016,chen_TopologicalSpinExcitations_PhysRevX_2018}, directly favoring opposite spin-winding chiralities ($\vec{Q}_A = -\vec{Q}_B$). Finally, in buckled honeycomb layers \cite{wu_HubbardModelPhysicsTransition_PhysRevLett_2018,shi_AdiabaticApproximationAharonovCasher_PhysRevB_2024,devakul_MagicTwistedTransition_NatCommun_2021}, polar substrates, or gated moir\'e bilayers where sublattice inversion symmetry is explicitly broken ($M \neq 0$), staggered exchange anisotropies provide additional pinning for counter-rotating chiral order.

The six-fold symmetric structure of the topological phase diagram in $(Q_x, Q_y)$ space [Fig. \ref{fig:phase_diagrams}(h)] carries direct experimental consequences. While $C_3$ lattice rotations map the three $\Gamma$--$K$ (or $\Gamma$--$K'$) valleys onto one another with the same Chern number, mirror reflections across the $\Gamma$--$M_{1,2,3}$ axes reverse the spiral chirality and flip the sign of $C$. Consequently, the ground-state energy landscape exhibits six symmetry-equivalent minima in the interior of the BZ---three supporting $C = +1$ and three supporting $C = -1$---which merge into two inequivalent valley minima at the zone corners $K$ and $K'$ (up to reciprocal-lattice translations). In bulk samples, spontaneous symmetry breaking among these degenerate wavevectors will naturally form chiral domains with opposite anomalous Hall signs ($\sigma_{xy} = \pm e^2/h$). Although the coplanar spiral carries zero net spin magnetization, the topological band structure generates a finite orbital magnetization proportional to $C$ \cite{xiao_BerryPhaseEffects_RevModPhys_2010,thonhauser_OrbitalMagnetizationPeriodic_PhysRevLett_2005}, enabling a single chiral domain to be selected by cooling in a weak out-of-plane magnetic field or imaged locally via scanning Kerr microscopy \cite{kapitulnik_PolarKerrEffect_NewJPhys_2009,xia_PolarKerrEffectMeasurements_PhysRevLett_2008}. Moreover, because the $C = \pm 1$ petals are separated by trivial corridors pinned along the $\Gamma$--$M_{1,2,3}$ mirror lines, breaking $C_3$ symmetry through small uniaxial strain \cite{pereira_TightbindingApproachUniaxial_PhysRevB_2009} provides a continuous tuning knob to steer $\vec{Q}_0$ across a mirror axis and switch the quantized anomalous Hall response on and off.

Finally, our model is relevant to several classes of frustrated honeycomb materials and tunable quantum simulators. Among solid-state candidates, quasi-two-dimensional honeycomb magnets with competing NN and NNN exchange couplings---such as the bismuth-based honeycomb AFM $\mathrm{Bi}_3\mathrm{Mn}_4\mathrm{O}_{12}(\mathrm{NO}_3)$ \cite{matsuda_DisorderedGroundState_PhysRevLett_2010}, transition-metal phosphorus trichalcogenides $M\mathrm{P}X_3$ ($M = \mathrm{Mn}, \mathrm{Fe}, \mathrm{Ni}$; $X = \mathrm{S}, \mathrm{Se}$) \cite{joy_MagnetismLayeredTransitionmetal_PhysRevB_1992,wildes_MagneticStructureQuasitwodimensional_PhysRevB_2015}, and strained or pressurized chromium trihalides \cite{webster_StraintunableMagneticAnisotropy_PhysRevB_2018,mondal_EffectHydrostaticPressure_PhysRevB_2019}, transition-metal dichalcogenides \cite{mellado_MagneticMoireSystems_JPhysCondensMatter_2025,wu_HubbardModelPhysicsTransition_PhysRevLett_2018,tang_SimulationHubbardModel_Nature_2020,regan_MottGeneralizedWigner_Nature_2020,xu_CorrelatedInsulatingStates_Nature_2020}---realize tunable $J'/J$ frustration ratios capable of stabilizing noncollinear spiral spin correlations. In these compounds, electrostatic gating, chemical doping, or hydrostatic pressure can narrow the Mott charge gap so that itinerant carriers couple directly to the chiral magnetic background. Furthermore, moir\'e superlattices that realize effective honeycomb Hubbard models \cite{wu_HubbardModelPhysicsTransition_PhysRevLett_2018,devakul_MagicTwistedTransition_NatCommun_2021}. Besides ultracold fermionic atoms in tunable optical honeycomb lattices \cite{tarruell_CreatingMovingMerging_Nature_2012} offer clean experimental platforms where the hopping ratio $t'/t$, staggered sublattice potential $M$, and magnetic frustration can be controlled independently.

In summary, we have demonstrated that strong electron correlations and magnetic frustration can cooperate to spontaneously stabilize a topological Chern insulator on a honeycomb lattice without spin-orbit coupling or external magnetic fields. By analyzing the infinite-$U$ $t$--$t'$--$J$--$J'$ model in the presence of coplanar, counter-rotating spiral spin textures, we showed that itinerant electron hopping across a chiral magnetic background imparts a valley-contrasting Berry phase that opens a bulk topological gap with quantized Chern number $|C| = 1$ and chiral edge states. Our symmetry and Berry-curvature analyses reveal a stark anisotropy across wavevector space: while lattice mirror symmetries forbid a topological response along the $\Gamma$--$M_{1,2,3}$ lines ($C = 0$), spiral wavevectors along $\Gamma$--$K$ and $\Gamma$--$K'$ support broad $|C| = 1$ insulating regimes bounded by the analytical Dirac gap-closing conditions. Minimizing the total ground-state energy confirms that AFM NNN exchange ($J'$) frustrates collinear order and spontaneously locks the ordering wavevector $\vec{Q}_{\text{min}}$ into these topological lobes. Moreover, coupling to itinerant electrons substantially expands the spiral phase beyond the classical $J'/J > 1/6$ frustration threshold of localized honeycomb magnets, locking $\vec{Q}_{\text{min}}$ into the topological regime even at weak exchange frustration and FM NN coupling.

Our results establish frustrated spin spirals as an intrinsic, interaction-driven mechanism for generating quantum anomalous Hall physics in correlated honeycomb systems. Extending this framework to include finite carrier doping, competing valence-bond-solid fluctuations, and multi-orbital Hund's interactions offers promising directions for future theoretical work and provides concrete design principles for realizing spontaneous Chern insulators in frustrated honeycomb magnets and tunable moir\'e heterostructures.

\begin{acknowledgments}
K.K.K would like to thank Vikram Tripathi, Aleksander Razkov, Pavel Maksimov for stimulating discussions and helpful comments on the manuscript. K.K.K acknowledges the financial support from the Foundation for the Advancement of Theoretical Physics and Mathematics ”Basis” for grant \# 23-1-4-63-1.
\end{acknowledgments}

\appendix

\section{Derivation of the Effective Hamiltonian in the $su(2|1)$ Representation}
\label{app:tJ_model}

In this appendix, we derive the effective low-energy Hamiltonian [Eqs.~(\ref{1.2})--(\ref{1.7})] and total ground-state energy~(\ref{E_tot}) from the infinite-$U$ honeycomb $t$--$t'$--$J$--$J'$ model~(\ref{1.1}) using the $su(2|1)$ coherent-state representation~\cite{perelomov_GeneralizedCoherentStates__1986,ferraz_EffectiveActionStrongly_NuclearPhysicsB_2011,kesharpu_MethodTreatStrongly_JPhysCondensMatter_2025,kesharpu_ProposalRealizingMajorana_PhysRevB_2024}.

\subsection{Hubbard Operator Projection and $su(2|1)$ Coherent States}

In the strong-coupling Mott limit ($U \gg |t|, |t'|$), doubly occupied states $\ket{\uparrow\downarrow}$ are projected out of the local Hilbert space via the Gutzwiller projector $\mathrm{P} = \prod_{i} (1 - n_{i\uparrow} n_{i\downarrow})$. Introducing the local Hubbard operators $X_{i}^{pq} = \ket{p}_{i}\bra{q}_{i}$ ($p,q \in \{\uparrow, \downarrow, 0\}$), the projected electron operators satisfy $\tilde{c}_{i\sigma} = X_{i}^{0\sigma}$ and $\tilde{c}^{\dagger}_{i\sigma} = X_{i}^{\sigma 0}$, while the local spin operator reads $\vec{\mathcal{S}}_i = \frac{1}{2}\sum_{\alpha\beta} X_i^{\alpha\beta}\vec{\tau}_{\alpha\beta}$.

To enforce the no-double-occupancy constraint without auxiliary gauge fields, we parameterize the local three-dimensional Hilbert space at each site $i$ via the $su(2|1)$ coherent state~\cite{ferraz_EffectiveActionStrongly_NuclearPhysicsB_2011,kesharpu_MethodTreatStrongly_JPhysCondensMatter_2025}:
\begin{equation}
\ket{z_i, \xi_i} = \frac{\ket{\uparrow}_i + z_i\ket{\downarrow}_i + \xi_i\ket{0}_i}{\mathcal{N}_i},
\label{app_coherent}
\end{equation}
where $z_i$ is a complex bosonic variable describing the local spin orientation and $\xi_i$ is an odd Grassmann variable representing the spinless fermionic charge carrier ($\xi_i^2 = \bar{\xi}_i^2 = 0$). Rescaling the Grassmann fields to satisfy canonical anti-commutation relations~\cite{ferraz_EffectiveActionStrongly_NuclearPhysicsB_2011} reduces the normalization factor purely to the spin sector, $\mathcal{N}_i = \sqrt{1 + |z_i|^2 + |\xi_{i}|^{2}}$.

Evaluating the expectation values $X_i^{pq}(z,\xi) = \bra{z_i, \xi_i} X_i^{pq} \ket{z_i, \xi_i}$ yields the classical superfield symbols~\cite{kesharpu_MethodTreatStrongly_JPhysCondensMatter_2025,kesharpu_ProposalRealizingMajorana_PhysRevB_2024}:
\begin{align}
X_i^{\uparrow 0} &= \frac{\xi_i}{\mathcal{N}_i^2}, \qquad
X_i^{\downarrow 0} = \frac{\bar{z}_i\xi_i}{\mathcal{N}_i^2}, \nonumber \\
X_i^{0\uparrow} &= \frac{\bar{\xi}_i}{\mathcal{N}_i^2}, \qquad
X_i^{0\downarrow} = \frac{z_i\bar{\xi}_i}{\mathcal{N}_i^2}, \nonumber \\
\sum_{\sigma} X_i^{\sigma\sigma} &= 1 - X_i^{00} = 1 - \frac{\xi_i\bar{\xi}_i}{\mathcal{N}_i^2}.
\label{app_X_symbols}
\end{align}
Substituting Eq.~(\ref{app_X_symbols}) into the hopping terms of Eq.~(\ref{1.1}) separates the charge bilinears $\xi_i\bar{\xi}_j$ from the spin-overlap factors:
\begin{align}
H_{\mathrm{NN}} &= t \sum_{\langle ij \rangle} \frac{\xi_i\bar{\xi}_j(1 + \bar{z}_i z_j)}{\mathcal{N}_i \mathcal{N}_j} + \mathrm{H.c.}, \label{app_HNN_z} \\
H_{\mathrm{NNN}} &= t' \sum_{\langle\langle ij \rangle\rangle} \frac{\xi_i\bar{\xi}_j(1 + \bar{z}_i z_j)}{\mathcal{N}_i \mathcal{N}_j} + \mathrm{H.c.} \label{app_HNNN_z}
\end{align}
Similarly, the local on-site potential term on sublattice $\alpha \in \{A, B\}$ becomes $\mu_\alpha \sum_{i\in\alpha} (1 - \xi_i\bar{\xi}_i / \mathcal{N}_i^2)$, which after normal ordering ($\xi_i\bar{\xi}_i = 1 - \bar{\xi}_i\xi_i$) shifts the fermionic chemical potential by $\mu_\alpha$.

\subsection{Coplanar Spiral Background and Momentum-Space Reduction}

In the singly occupied spin sector, the local spin expectation value $\vec{S}_i = \frac{1}{2}\langle z_i | \vec{\tau} | z_i \rangle$ maps onto the complex spin field $z_i = \rho_i e^{i\theta_i}$ via stereographic projection~\cite{kesharpu_ProposalRealizingMajorana_PhysRevB_2024}:
\begin{equation}
S_i^+ = \frac{z_i}{1 + |z_i|^2}, \qquad
S_i^- = \frac{\bar{z}_i}{1 + |z_i|^2}, \qquad
S_i^z = \frac{1}{2}\left(\frac{1 - |z_i|^2}{1 + |z_i|^2}\right).
\label{app_stereo}
\end{equation}
By $SU(2)$ spin-rotation invariance, a coplanar spiral state can be oriented within the $(x,y)$ spin plane ($S_i^z = 0$), fixing the spin modulus to the equator $\rho_i = |z_i| = 1$ ($\mathcal{N}_i = \sqrt{2}$), while gapped out-of-plane amplitude fluctuations are neglected at low energies~\cite{kesharpu_ProposalRealizingMajorana_PhysRevB_2024}. Setting $z_i = e^{i\theta_i}$ simplifies the spin overlap in Eqs.~(\ref{app_HNN_z}) and~(\ref{app_HNNN_z}) to
\begin{equation}
\frac{1 + \bar{z}_i z_j}{\mathcal{N}_i \mathcal{N}_j} = \frac{1}{2}\left(1 + e^{i(\theta_j - \theta_i)}\right),
\label{app_overlap}
\end{equation}
which directly yields Eqs.~(\ref{1.2}) and~(\ref{1.3}) of the main text.

Imposing the counter-rotating spiral ansatz $\theta_{i\in A} = \vec{Q}\cdot\vec{R}_i$ and $\theta_{j\in B} = -\vec{Q}\cdot\vec{R}_j$, the phase differences across the NN vectors $\vec{e}_a$ and NNN vectors $\vec{f}_a$ give the hopping amplitudes $\frac{t}{2}(1 + e^{i\vec{e}_a\cdot\vec{Q}})$ and $\frac{t'}{2}(1 + e^{\pm i\vec{f}_a\cdot\vec{Q}})$, respectively. Performing the sublattice Fourier transform $\xi_{i\alpha} = N^{-1/2}\sum_{\vec{k}} e^{i\vec{k}\cdot\vec{R}_i} f_{\vec{k}\alpha}$ ($\alpha = A, B$) yields the $2\times 2$ Bloch Hamiltonian~(\ref{h_mom}) and quasiparticle bands~(\ref{1.7}).

Finally, evaluating the superexchange Hamiltonian~(\ref{H_exchange}) in the coherent-state basis~(\ref{app_coherent}) gives $\vec{\mathcal{S}}_i \cdot \vec{\mathcal{S}}_j = (\bar{\xi}_i\xi_i)(\bar{\xi}_j\xi_j)\,\vec{S}_i\cdot\vec{S}_j$. For the planar spin configuration $\vec{S}_i = \frac{1}{2}(\cos\theta_i, \sin\theta_i, 0)$, the spin dot product reduces to $\vec{S}_i\cdot\vec{S}_j = \frac{1}{4}\cos(\theta_j - \theta_i)$. At half filling ($\langle\bar{\xi}_i\xi_i\rangle = 1$), summing over the three NN bonds and six NNN bonds (three on each sublattice) per unit cell yields the magnetic exchange energy in Eq.~(\ref{E_tot}).


%

\end{document}